\documentclass{article}
\usepackage{graphicx} 
\usepackage{adjustbox}
\usepackage{natbib}
\usepackage{amssymb}
\usepackage{amsmath}
\usepackage{titlesec}
\usepackage{array}
\usepackage{xurl}
\usepackage{xcolor}
\usepackage[breaklinks]{hyperref}
\usepackage{float}
\usepackage{threeparttable}
\usepackage[utf8]{inputenc}
\usepackage{subcaption} % Aggiungi al preambolo
\usepackage{csquotes}

\title{Semantic Dispersion in Earnings Conference Calls and Stock Market Reactions}
\author{Pierpaolo Luchetti$^a$, Roy Cerqueti$^{a,b}$
\vspace{0.5cm}\\
$^a$ Department of Social and Economic Sciences\\ Sapienza University of Rome \\ 
P.le Aldo Moro 5, I-00185 Rome, Italy\\
\texttt{\{roy.cerqueti,pierpaolo.luchetti\}@uniroma1.it}
\vspace{0.3cm}\\
$^b$
GRANEM, University of Angers \\ 
SFR CONFLUENCES, F-49000 Angers, France}
\titlelabel{\thetitle.\ }

\begin{document}

\maketitle

\begin{abstract}
Earnings conference calls are an important channel through which firms can reduce information asymmetry between managers and investors. However, managers may not always use these calls to provide a clear and transparent representation of the firm’s current situation, particularly when disclosing unfavorable news. In this context, not only the content of the information disclosed matters, but also the way in which such information is communicated to the market. Ambiguous or opaque messages may impair investors’ ability to correctly interpret the underlying information.
In this paper, we examine the relationship between semantic dispersion in earnings conference calls and subsequent cumulative abnormal stock returns over 1, 30, and 60 trading-day horizons. Semantic dispersion is measured using cosine similarity across sentences within each call. We find that higher levels of semantic dispersion predict lower cumulative abnormal stock returns over the subsequent 30 trading days. 
\\

\end{abstract}

\section{Introduction}
The effect of information releases on financial markets has long attracted substantial attention in the academic literature. Research in this area has examined a wide range of public information channels through which investors may form expectations and incorporate new signals into prices. These include corporate fundamentals disclosed to investors, such as accounting earnings and financial statements \citep{beaver1968information}, financial news published by the media \citep{tetlock2007giving}, the linguistic properties of corporate disclosures \citep{li2008annual}, broader measures of investor sentiment and attention \citep{da2011search} and alternative data sources such as vocal characteristics \citep{hobson2012analyzing, burgoon2016spoken}. Taken together, these studies show that market participants process information not only from firms’ formal financial disclosures, but also from textual, behavioral, and alternative sources that may reveal relevant signals. Recent evidence further indicates that textual features extracted from earnings call transcripts contain forward-looking information beyond conventional financial variables and textual characteristics of annual reports \citep{hao2025bankruptcy}.

Within this broader literature, earnings conference calls have received particular attention. These calls are especially relevant because they represent a recurring and structured setting in which firms communicate financial results, discuss recent performance, and provide information to market participants. Typically held on a quarterly basis, earnings calls include both a management presentation and a question-and-answer (Q\&A) session, during which financial analysts can request clarifications and additional details. In principle, these calls should reduce information asymmetry between firms and investors by allowing managers to disclose information beyond the numerical content of financial statements.

A central strand of the literature, therefore, focuses not only on the financial results disclosed by firms, but also how these results are communicated. While earnings figures are clearly important for market valuation and investor expectations \citep{numbers1968empirical}, investors also appear to respond to the readability of corporate disclosures \citep{rennekamp2012processing}. For instance, \citep{price2012earnings} examine the tone of management during earnings conference calls and its association with stock returns. \citep{mayew2012power} shows that managers’ vocal delivery during earnings calls can provide information about future firm performance.

Another important line of research focuses on the interactive component of earnings calls, namely the Q\&A session. This part of the call is particularly informative because analysts can ask for clarification and probe areas of uncertainty, prompting management to provide additional details beyond the prepared remarks. Several studies investigate whether managers provide direct answers or instead engage in evasive communication. For example, recent work analyzed topic-shifting behavior as a managerial strategy through which managers can steer the discussion and shape the narrative of the call \citep{dai2026controlling}. 

In this context, the way in which firms communicate information to external stakeholders becomes particularly important. Earnings conference calls are especially suitable for studying this aspect because the first part consists of prepared remarks, which are drafted in advance by the firm and therefore reflect a relatively controlled communication strategy. Compared with the prepared remarks, the Q\&A section is generally less scripted and may therefore capture a different dimension of corporate communication. 
\\
Focusing on the prepared section of earnings calls allows the examination of how firms strategically structure the information they choose to disclose. More generally, evidence from the voluntary disclosure literature indicates that corporate communication policies reflect strategic managerial choices and may respond to the broader disclosure environment in which firms operate \citep{tuo2020industry}. Evidence from the psychology literature suggests that the effectiveness of a message depends not only on its content, but also on how information is organized and presented \citep{nisbett1981dilution}. Consistent with this view, \citep{fanning2015unintended} show that individuals’ attention may be diluted away from predictive information when it is accompanied by irrelevant signals. 
Related work on information overload similarly shows that excessive information, arguments, examples, or data points presented within the same communication flow can generate lower comprehension of the key message \citep{eppler2004concept}. In this sense, more information does not necessarily improve decision-making. Beyond a certain threshold, additional information may reduce the effectiveness with which individuals make decision \citep{o1980individuals}. 
\\
Research shows that disclosure opacity, linguistic complexity, and the structure of corporate reports can affect how investors interpret firm performance and risk. For example, less readable or more complex disclosures may obscure negative information and make it harder for investors to fully incorporate adverse signals into prices \citep{li2008annual}. Related studies link opacity in financial reporting to lower firm-specific information revelation and higher crash risk \citep{jin2006r2, hutton2009opaque}. Evidence also indicates that greater topical dispersion in risk factor disclosures is linked to higher stock price crash risk \citep{li2019topical}.
However, greater textual complexity does not necessarily imply managerial obfuscation. Recent evidence suggests that complex corporate disclosures may contain both obfuscating and informative components and may, in some settings, be associated with improvements in firms’ information environments \citep{davis2026does}.
The opposite communication strategy may occur when firms disclose favorable information. If managers aim to make a positive message more salient, they may concentrate attention on a narrower set of themes and repeat similar arguments throughout the prepared remarks. Research on repetition and perceived truth suggests that repeated exposure to the same information can increase familiarity and perceived validity \citep{hasher1977frequency}. 
\\
Accordingly, repetition may strengthen the perceived importance of a favorable message, whereas semantic dispersion across different topics may dilute the salience of an unfavorable one. Managers’ incentives to shape the communication of unfavorable information may be particularly relevant around negative earnings surprises. Recent evidence shows that the stock-price penalty associated with missing analyst forecasts varies substantially with firms’ information environments and pre-announcement market expectations \citep{bischoff2026factors}.

The central idea of this study is therefore to examine whether firms use a form of semantic dispersion when communicating their financial results. More specifically,  we test whether firms whose managers use semantic dispersion strategically to diffuse investors’ attention exhibit lower future returns, consistent with the possibility that dispersed narratives attenuate the immediate market reaction to bad news. Conversely, we investigate whether firms, whose communication is concentrated around more semantically similar topics, experience higher future returns, as focused narratives may enhance the salience of favorable information and strengthen investors’ response to good news.
\\
To test this hypothesis, we rely on Natural Language Processing methods and focus exclusively on the prepared remarks of earnings conference calls, excluding the Q\&A section. Our measure is based on the cosine similarity between sentences within the prepared speech. Lower average semantic similarity indicates that the speech contains sentences that are less closely related in meaning, and we interpret this as greater semantic dispersion. Higher semantic similarity, by contrast, indicates that the prepared remarks are more focused on a narrower set of related themes. We then examine whether this measure is associated with subsequent abnormal returns and trading volume.

The literature on earnings calls is extensive and employs a wide range of methodological approaches. In particular, some contributions rely on bag-of-words approaches, such as \citep{price2012earnings, jiang2019manager}, while others employ topic-modeling techniques, including Latent Dirichlet Allocation, as in \citep{jin2024business}.
\\
To the best of our knowledge, no study has examined cosine similarity across sentences in earnings calls in relation to stock returns. 
The studies most closely related to ours are \cite{price2012earnings} and \cite{allee2015structure}, both of which examine earnings conference calls. \cite{price2012earnings} investigates whether the linguistic tone of conference calls, measured through the relative frequency of positive versus negative, active versus passive, strong versus weak, and overstatement versus understatement words, predicts abnormal returns and trading volume. In the present paper, we adopt and suit to our context the methodological proposal of \cite{price2012earnings}. Differently, \cite{allee2015structure} focus on tone dispersion, defined as the extent to which positive and negative tone words are evenly distributed across different segments of conference call narratives.
First, while their measures rely on the frequency and distribution of dictionary-based tone words, our approach captures semantic relatedness across sentences using contextual embeddings. This allows us to investigate the relationship between negative results or news and managers’ tendency, during earnings calls, to dilute the communicative message by increasing the opacity and semantic dispersion of their discourse. Conversely, we examine the relationship between positive results or news and managers’ tendency to reinforce the message by concentrating their communication around a more coherent and recurrent set of themes. Second, our research question is conceptually distinct. Rather than asking whether the number of positive or negative words, or the distribution of tone-bearing words across the narrative, is associated with market outcomes, we examine whether the underlying content of the call is concentrated around a narrow set of themes or dispersed across semantically distinct topics, and whether this semantic concentration or dispersion affects returns.

This paper is organised as follows. Section \ref{dataset} describes the dataset construction process in detail, with the aim of ensuring replicability. Section \ref{metho} outlines the empirical methodology used in the analysis. Section \ref{Results} presents and discusses the results, while Section \ref{Conclusion} provides the concluding remarks.

\section{Dataset building}\label{dataset}
This section describes the construction of the dataset employed in our empirical analysis and is intended to ensure full replicability of the results reported in the following sections. All data were retrieved from Bloomberg Terminal.
We first identified the constituents of the NASDAQ-100 index as of January 1, 2014. For each of these firms we collected the transcripts of quarterly earnings calls released over the subsequent eleven-year window, from January 1, 2014, to December 31, 2024. Transcripts were obtained through the Bloomberg function ``DS TA \textless GO\textgreater", selecting, for each firm and each available quarter within the reference period, the document classified as ``Earnings Call". This procedure yielded a total of 3,413 transcripts.
\\
It is worth emphasizing that our analysis is not conducted on the NASDAQ-100 index per se, but rather on the set of firms that composed the index at a specific point in time. Subsequent changes in the composition of the index, whether through the addition of new companies or the exclusion of existing constituents, do not affect our sample, as we fixed the list of firms as of January 1, 2014 and held it constant throughout the sample period. This design choice is motivated by the need to mitigate survivorship bias: on the one hand, we retain in the sample those firms whose deteriorating performance eventually eroded their market capitalization and, in some cases, led to their removal from the index; on the other hand, we exclude firms that joined the index over the sample period as a consequence of their rising market capitalization. 
\\
The number of transcripts actually collected is therefore somewhat lower than the theoretical maximum, as several firms ceased publishing earnings calls during the sample period following delisting events. In addition, earnings call transcripts were unavailable on Bloomberg for 5 of the original 100 companies, which were consequently excluded from the analysis. The final cross-section underlying our dataset consists of 95 firms.
\\
Once the transcripts were retrieved, we proceeded to extract the portions of text relevant to our investigation. This step was facilitated by the homogeneous structure and formatting of Bloomberg earnings call documents. As a preliminary check, we verified through a Python code that the layout of all transcripts (i.e., the position of the header and footer) was consistent across documents, thereby ensuring that the body of text to be extracted was located in the same relative position throughout the corpus.
Quarterly earnings calls are typically organized into four sections: (i) an introductory section containing the title of the call, the list of company representatives, and the list of participating analysts; (ii) a brief introduction delivered by the operator; (iii) the prepared remarks delivered by the firm's management; and (iv) a question-and-answer session. 
\\
Since our objective is to examine whether firms strategically employ a semantic dispersion in communicating with investors, we restricted our attention to the third section, which contains the prepared remarks. The first two follow a standardized format and do not provide any incremental information relevant to our research question, while the Q\&A segment is driven by the topics raised by the analysts rather than by the firm's own disclosure strategy and was therefore excluded as well.
Text extraction was simplified by the standardized formatting of speaker identifiers. 
\\
The beginning of the prepared remarks is preceded by the name of the speaker followed by a code of the form ``\{BIO X\allowbreak X\allowbreak X\allowbreak X\allowbreak X\allowbreak X\allowbreak X\allowbreak X \textless GO\textgreater\}", where \enquote{X\allowbreak X\allowbreak X\allowbreak X\allowbreak X\allowbreak X\allowbreak X\allowbreak X} denotes an eight-digit identifier. The end of the prepared remarks is in turn marked by the header of the following section, labeled either ``Questions And Answers" or ``Q\&A". Within the prepared remarks, different company executives take turns speaking, and each of their interventions is preceded by the ``\{BIO X\allowbreak X\allowbreak X\allowbreak X\allowbreak X\allowbreak X\allowbreak X\allowbreak X \textless GO\textgreater\}" code. This recurring pattern made it straightforward to systematically remove speaker identifiers from the corpus while retaining exclusively the substantive content of the firm's address to investors.
\\
A small number of transcripts deviated from this standard structure. In 12 transcripts, the Q\&A section was absent; in these cases, the extraction routine simply collected the prepared remarks up to the end of the document, without affecting the quality of the extracted text. Conversely, 6 transcripts contained only the Q\&A section and no prepared remarks, while in some cases the Q\&A section did not follow the standard format. To ensure consistency, these observations were excluded from the sample.
\\
In addition to the textual data, we retrieved from Bloomberg, market and accounting variables that are used in the empirical analyses presented in the following chapter. For each firm in the sample we collected daily closing prices, daily returns adjusted for dividends, daily trading volume, quarterly earnings per share, quarterly leverage, quarterly return on assets and quarterly market capitalization. For having a clear view of the considered financial variables and taking into account how to compute them, we relegate the description of market and accounting variables to the next methodological section.

\section{Methodology}\label{metho}
After extracting the speeches from each earnings call transcript, the next step consists of segmenting them into sentences. To this end, we employ Stanza, an open-source Python natural language processing toolkit \citep{qi2020stanza}, which tokenizes text and groups tokens into sentences by relying on linguistic and semantic considerations. This procedure allows us to obtain sentence-level units that generally preserve semantic coherence. However, in some cases, the sentence segmentation model produces extremely short sentences, occasionally consisting of only a few words, while still being semantically correct. Since such short units may be unsuitable for subsequent semantic similarity analyses, we introduce a minimum sentence-length constraint of 15 words. Specifically, after the initial sentence segmentation, each sentence containing fewer than 15 words is merged either with the preceding or with the following sentence, depending on which combination produces the highest semantic coherence. The decision to merge a short sentence with the preceding or subsequent one is made using the all-roberta-large-v1 Sentence-Transformers model \citep{reimers2019sentence}, which is based on the RoBERTa architecture \citep{liu2019roberta}. For each short sentence, we compute its cosine similarity with both the previous and the next sentence, and merge it with the sentence showing the highest semantic similarity. When the short sentence occurs at the beginning of the speech, it is necessarily merged with the following sentence; conversely, when it occurs at the end of the speech, it is merged with the preceding sentence.
\\
After obtaining the final set of sentence-level units, we inspect the distribution of the number of sentences across earnings calls. Based on this assessment, we decide to exclude transcripts containing fewer than 40 sentences. This filtering criterion is introduced because some earnings calls are extremely short and, after a brief introductory section, move almost immediately to the Q\&A session. We exclude these observations because their limited length would make it difficult to extract information related to the semantic dispersion. We consider 40 sentences to be a reasonable threshold, as it allows us to remove transcripts that are too short and mainly focused on Q\&A, while avoiding an excessive reduction in the size of the sample. Following this filtering step, the final sample consists of 3,053 earnings call transcripts.
\\
Once the sentence-level representation of each earnings call is obtained, we proceed by constructing a semantic similarity matrix for each transcript. Specifically, for each speech, we assess the degree of semantic similarity between sentences by computing the cosine similarity for every pair of sentences. Importantly, the choice of cosine similarity as a distance measure is motivated by its appropriateness in the considered text analysis context (see \cite{kirisci}, where such a measure is discussed and extended; see also the references therein contained). As a result, each sentence is associated with a set of similarity scores ranging from -1 to 1, where higher values indicate greater semantic similarity between the considered sentence and the others. Semantic similarity is computed using the all-roberta-large-v1 model. Accordingly, for each earnings call, we obtain a square similarity matrix in which both rows and columns correspond to the sentences of the transcript. Each cell of the matrix reports the cosine similarity between the corresponding pair of sentences, while the main diagonal contains values equal to 1, reflecting the perfect similarity of each sentence with itself. Once the similarity matrix is obtained for each earnings call, the next step is to summarize the so-called semantic dispersion through a single scalar measure.
\\
To this end, we proceed as follows. Let $k \in \{1,\dots,K\}$ denote a generic prepared remarks-section (i.e. the specific section containing the prepared remarks in the earnings call), and let $\{ s_1^{k}, s_2^{k}, \dots, s_{J_k}^{k} \}$ be the set of $J_k$ sentences composing it, where $i,j \in \{1,\dots,J_k\}$ denote generic sentence indices within the statement. We define by
$C_{k} \in \mathbb{R}^{J_k \times J_k}$ the cosine similarity matrix for the sentences in prepared remarks $k$. Its generic element, $c_{ij}^{k} \in [-1,1]$, represents the semantic similarity between sentence $i$ and sentence $j$.
Then, we compute the average similarity $\bar{c}_{i}^{k}$ for each sentence $i$ in prepared remarks $k$ with respect to all the other sentences in the same statement. We exclude from this computation the main diagonal element $c_{ii}^{k} = 1$. The procedure can be formalized as follows:
\begin{equation}
\bar{c}_{i}^{k} = \frac{\sum_{j=1}^{J_k} c_{ij}^{k} \cdot \mathbb{I}(j \neq i) }{J_k - 1}, \quad i = 1, \dots, J_k,  
\end{equation}
where $\mathbb{I}(\bullet)$ is the indicator function equal to one when condition $\bullet $ is satisfied and zero otherwise. By construction, $ -1 \leq \bar{c}_{i}^{k} \leq 1$.

After obtaining the vector of average similarity values,
$\bar{c}^{k} = \left( \bar{c}_{1}^{k}, \dots, \bar{c}_{J_k}^{k} \right)$, we partition the sentences of statement $k$ into two subsets using a threshold $\tau \in [-1,1]$. As we will see, such a threshold will be suitably set in the empirical analysis to  $\tau=0.320$ (see Section \ref{Results}).

\begin{equation}
L^{k} = \{ i : \bar{c}_{i}^{k} < \tau \}, \quad
H^{k} = \{ i : \bar{c}_{i}^{k} \geq \tau \}
\label{set}
\end{equation}
The subset $L^{k}$ contains sentences with low average similarity relative to the rest of the statement, which are therefore candidates for representing distinctive or less recurrent content. Conversely, $H^{k}$ contains sentences with high average similarity, corresponding to more redundant content or content that is thematically closer to the rest of the statement.
Based on this partition, we construct the following normalized dispersion indicator:

\begin{equation}
Dispersion^{k} = \frac{1}{2  J_k}\cdot\frac{\sum_{i \in L^{k}} (\tau-\bar{c}_{i}^{k})}{\sum_{i \in H^{k}} (\bar{c}_{i}^{k}- \tau) + 1},
\label{Disp}
\end{equation}
with the conventional agreement that $\sum_{i \in L^{k} } (\tau-\bar{c}_{i}^{k})=\sum_{i \in H^{k} } (\bar{c}_{i}^{k}- \tau) =0$ when $L^{k} =H^{k} =\emptyset$.
By construction, $0 \leq Dispersion^{k} < 1$. Such an indicator increases as the presence of semantically distinctive sentences within the prepared remarks grows.

After constructing the semantic dispersion measure $Dispersion^{k}$ in \eqref{Disp}, we examine its association with subsequent stock market returns and volumes. The empirical methodology used to assess the effect of the dispersion measure on stock returns follows the framework proposed by \citep{price2012earnings}. Specifically, we first compute the daily excess returns for each firm in the sample. We denote the number of firms included in the sample considered at time $t$ by $N_t$ and collect such firms in the set $\{1,2,\dots, N_t\}$. For each trading day $t$ and firm $z=1, \dots, N_t$, the daily excess return is defined as the stock return of $z$ minus the equal-weighted average return of all other firms in the sample, excluding firm $z$: 
\begin{equation}
ER_{z,t} = R_{z,t} - \frac{1}{N_t - 1} \sum_{\substack{m=1 \\ m \neq z}}^{N_t} R_{m,t}
\label{ER}
\end{equation}

where $R_{z,t}$ denotes the return of firm $z$ on day $t$. This adjustment subtracts the average return of the other firms included in the analysis, providing a firm-level excess return measure. Daily returns adjusted for dividends are used for all firms in our dataset to ensure that the returns reflect total returns and to avoid understating the returns of dividend-paying firms.
We then compute cumulative abnormal returns over several event windows around the earnings call. 
To compare earning calls and cumulative abnormal returns, we now specify that earning calls are associated with firms. Thus, we consider a generic firm $z$ and define the set $\mathcal{K}_z=\{k=1, \dots, K: k \text{ is associated with firm } z\}$. We now take a firm $z$ and select one earnings call $\bar k \in \mathcal{K}_z$. For an easy notation, we set the time of this earnings call as $\zeta=0$, hence stating implicitly that negative times are related with past events with respect to the delivery of the earnings call $\bar k$.

The cumulative abnormal return over the event window collecting trading days between $\zeta=a$ and $\zeta=b$, with $a<b$, is defined as:
\begin{equation}
CAR^{k}(a,b) = \sum_{t \in [a,b]} ER_{k,t}.
\label{CAR_formula}
\end{equation}
The dependence of $CAR^{k}(a,b)$ on $z$ is conveniently omitted.
\\
We then proceed by computing the cumulative abnormal returns in some relevant cases. Specifically, we have:
\begin{equation}
\begin{aligned}
CAR^{k}(-1,1) &= \sum_{t \in [-1,1]} ER_{z,t}, \\
CAR^{k}(2,30) &= \sum_{t \in [2,30]} ER_{z,t}, \\
CAR^{k}(2,60) &= \sum_{t \in [2,60]} ER_{z,t}
\end{aligned}
\end{equation}
Notice that the short-window measure, $CAR^{k}(-1,1)$, captures the immediate market reaction around the earnings call. This three-day window is commonly used to assess the short-term informational effect of earnings-related disclosures \citep{davis2012beyond, henry2008investors}.
The longer-window measure, $CAR^{k}(2,60)$, is designed to capture post-announcement drift over a longer horizon. For instance, \citep{campbell2009caught}, provide evidence that post-announcement drift remains detectable for up to 60 days after the earnings announcement, although they find that its magnitude is smaller than that reported in \citep{bernard1989post}.
For this reason, we also introduce an intermediate window, $CAR^{k}(2,30)$. This additional measure allows us to examine whether the semantic dispersion is associated with return drift over a shorter post-announcement horizon and it is particularly useful for two reasons. First, it reduces the risk of contamination from subsequent earnings calls or other firm-specific events that may occur over longer horizons. Second, it accounts for the possibility that post-earnings-announcement drift has weakened over time, as suggested by \citep{campbell2009caught}. Since both $CAR^{k}(-1,1)$ and $CAR^{k}(2,60)$ are defined in terms of trading days in the reference literature \citep{price2012earnings}, our additional $CAR^{k}(2,30)$ measure is also computed from the 2nd through the 30th trading day after the conference call.
To assess the effect of the semantic dispersion measure on stock returns, we include several control variables in the empirical specification. Specifically, we control for unexpected earnings, trading volume, volatility, leverage, return on assets, market capitalization, and the length of the prepared remarks.
For each firm $z$ and earnings call $k \in \mathcal{K}_z$, we estimate the effect of the semantic dispersion measure $Dispersion^{k}$ on cumulative abnormal returns while controlling for these additional variables. The baseline regression specification is defined as follows: 

\begin{equation}
\begin{aligned}
CAR^{k}(a,b) =\ & \alpha + \beta_1 Dispersion^{k} + \beta_2 UE^{k} + \beta_3 Volume^{k} \\
& + \beta_4 Volatility^{k} + \beta_5 Leverage^{k} + \beta_6 ROA^{k} \\
& + \beta_7 MarketCap^{k} + \beta_8 Length^{k} + \varepsilon^{k}
\end{aligned}
\label{CAR_reg}
\end{equation}

Unexpected earnings, $UE^{k}$, are computed following \citep{price2012earnings} as:
\begin{equation}
UE^{k} = \frac{EPS_{k,q} - EPS_{k,q-4}}{Price_{k,q-4}}
\end{equation}

where $EPS_{k,q}$ denotes earnings per share for firm in the fiscal quarter associated with earnings call $k$, $EPS_{k,q-4}$ denotes earnings per share for the same fiscal quarter in the previous year, and $Price_{k,q-4}$ is the closing stock price at the end of that previous-year quarter.

The $EPS$ data are obtained from Bloomberg and are defined as net income available to common shareholders divided by the basic weighted average number of shares outstanding during the period. Trading volume is measured as the logarithm of the total number of shares traded on the earnings call date. Return on assets, ($ROA$) is measured as net income divided by total assets, multiplied by 100. Leverage is included as an additional control variable and is calculated as the ratio of total liabilities to total assets. In Bloomberg, total liabilities is defined as the sum of all current and non-current liabilities, expressed in millions, while total assets represent the sum of all short-term and long-term assets reported on the balance sheet, also expressed in millions. Market capitalization is also included among the control variables and is calculated as shares outstanding multiplied by the last closing price. Volatility is measured as the standard deviation of daily stock returns over the period from 90 to 10 trading days before the conference call. Finally, the length of the prepared remarks is measured as the number of sentences in the speech divided by 100. Overall, this empirical approach is consistent with the methodology adopted by \citep{price2012earnings}; therefore, further details on the construction of the control variables and the regression framework can be found in their study. 

In addition to the return-based analysis, we also examine the effect of the semantic dispersion measure on trading volume. To this end, we compute cumulative abnormal volume, $CAV$, over the same event windows used for cumulative abnormal returns.
Following \citep{barber2008all}, we first compute abnormal trading volume for firm $z$ at time $t$ as:

\begin{equation}
AV_{z,t} = \frac{V_{z,t}}{\bar{V}_{z,t}},
\end{equation}
where $V_{z,t}$ denotes the trading volume of firm $z$ on day $t$, and $\bar{V}_{z,t}$ is the average daily trading volume in the pre-event estimation window, i.e., from one year before to one trading day before time $t$.
\\
Specifically, the volume is calculated as:
\begin{equation}
\bar{V}_{z,t} = \frac{1}{252} \sum_{d=t-252}^{t-1} V_{z,d}
\end{equation}

We now include an earnings call $\bar k \in \mathcal{K}_z$. Also in this case we set $\zeta=0$ as the date of the earnings call, as we do in the analysis of the cumulative abnormal returns described above. 
\\
Thus, abnormal volume measures the extent to which trading activity on a given day deviates from the firm’s normal trading volume over the pre-event period.
We then compute cumulative abnormal volume over the following event windows:

\begin{equation}
\begin{aligned}
CAV^{k}(-1,1) &= \sum_{t \in [-1,1]} AV_{k,t}, \\
CAV^{k}(2,30) &= \sum_{t \in [2,30]} AV_{k,t}, \\
CAV^{k}(2,60) &= \sum_{t \in [2,60]} AV_{k,t}
\end{aligned}
\end{equation}

%However, we did not replicate the return-based regression specification by replacing $CAR$ with $CAV$. Instead, 
%We adopted the nonlinear (quadratic) specification regression reported in Equation \ref{CAV_reg}. 
We observe that trading volume may increase in response to both highly positive and highly negative information. Accordingly, following the logic of nonlinear relationship testing discussed by \citep{lind2010or, haans2016thinking}, we estimate the following quadratic regression model:
\begin{equation}
\begin{aligned}
CAV^{k}(a,b) =\ & \alpha + \beta_1 Dispersion^{k} + \beta_2 (Dispersion^{k})^2 + \beta_3 UE^{k} \\
& + \beta_4 Volatility^{k} + \beta_5 Leverage^{k} + \beta_6 ROA^{k} \\&+ \beta_7 MarketCap^{k} + \beta_8 Length^{k} + \varepsilon^{k}
\end{aligned}
\label{CAV_reg}
\end{equation}

\section{Results}\label{Results}

\begin{table}[H]
\centering
\caption{Summary statistics for Dispersion and number (No.) of sentences per speech}
\begin{tabular}{lcc}
Statistics & Dispersion & No. sentences per speech \\
 \\
Max. & 0.044 & 594.000 \\
Min. & $1.649 \times 10^{-4}$ & 40.000 \\
Mean ($\mu$) & 0.005 & 117.541 \\
Median & 0.003 & 113.000 \\
St. Deviation ($\sigma$) & 0.005 & 41.443 \\
Variance ($\sigma^2$) & $2.894 \times 10^{-5}$ & 1717.482 \\
Skewness & 2.783 & 2.250 \\
Kurtosis & 13.227 & 22.934 \\
Observations & 3,053 & 3,053 \\
\end{tabular}

\label{tab:dispersion_sentences_statistics}
\end{table}

The central column of Table \ref{tab:dispersion_sentences_statistics} reports the summary statistics for the Dispersion factor, computed according to Equation \ref{Disp} using a threshold value of $\tau=0.320$. This threshold is motivated by the distribution of $\bar{c}_{i}^{k}$, for $i=1,\ldots,J_k$ and for $k=1,\ldots,K$, whose mean and median are 0.321 and 0.325, respectively. Setting $\tau=0.320$ minimizes the occurrence of empty partitions: only one value of $k$ results in either $L^k$ or $H^k$, as defined in Equation \ref{set}, being empty, whereas setting $\tau=0.325$ results in a larger number of empty sets. The results are also robust to alternative threshold choices, as varying $\tau$ from 0.230 to 0.375 in increments of 0.005 does not alter the statistical significance of the estimates reported in Table \ref{tab:CAR}. Threshold values outside this range are not considered empirically meaningful given the distribution of $\bar{c}_{i}^{k}$. More extreme values of $\tau$ would assign the vast majority of observations to one of the two groups, leaving the complementary set, either $L^k$ or $H^k$, empty for a substantial number of values of $k$.  
\\
The Dispersion variable has a mean of 0.005 and a median of 0.003, indicating that observations are generally concentrated around relatively low values. This pattern is also supported by the positive skewness of the distribution. The standard deviation, equal to 0.005, suggests a certain degree of variation across speeches, although most observations remain clustered at low levels. Moreover, the high kurtosis value of 13.227 indicates a leptokurtic distribution, suggesting the presence of extreme observations more frequently than would be expected under a normal distribution.
The number of sentences per speech, reported in the third column of Table \ref{tab:dispersion_sentences_statistics}, varies across observations. On average, speeches contain approximately 117 sentences, with a median of 113 sentences. However, the range is relatively wide, from a minimum of 40 sentences, in line with the sample construction constraint described in Chapter \ref{metho}, to a maximum of 594 sentences. The standard deviation is equal to 41.443. The positive skewness of 2.250 and the high kurtosis of 22.934 indicate that the distribution of speech length is right-skewed and characterized by the presence of extreme observations.

\begin{table}[H]
\centering
\begin{threeparttable}
\caption{Descriptive statistics of CAR$(a,b)$ windows}
\label{tab:CAR_statistics}

\begin{tabular}{lccccccc}
 & Mean & Min. & P25 & Median & P75 & Max. & St. Dev. \\
 \\
$CAR(-1,1)$ & 0.026 & -71.019 & -3.864 & 0.075 & 3.918 & 117.803 & 7.336 \\
$CAR(2,30)$ & -0.073 & -59.056 & -4.549 & -0.169 & 4.285 & 84.113 & 8.587 \\
$CAR(2,60)$ & 0.109 & -156.220 & -6.138 & 0.176 & 6.485 & 89.728 & 12.501 \\
\end{tabular}

\vspace{0.2cm}

\begin{tablenotes}[flushleft]
\footnotesize
\item[] CAR$(a,b)$ is computed according to Equation \ref{CAR_formula}. 
“P25” and “P75” represent the 25th and 75th percentiles, respectively. 
Day 0 is the earnings conference call date. All values are reported in percentages.
\end{tablenotes}

\end{threeparttable}
\end{table}

Table \ref{tab:CAR_statistics} reports the descriptive statistics for cumulative abnormal returns across three event windows. $CAR(-1,1)$ has a mean of 0.026 and a median of 0.075. $CAR(2,30)$ displays a slightly negative mean of $-0.073$ and a median of $-0.169$, whereas $CAR(2,60)$ shows a small positive mean of 0.109 and a median of 0.176.
The distribution of $CARs$ exhibits substantial heterogeneity across all event windows. The standard deviation increases from 7.336 in the short-term window to 8.587 and 12.501 in the $CAR(2,30)$ and $CAR(2,60)$ windows, respectively. $CAR(-1,1)$ ranges from $-71.019$ to 117.803, $CAR(2,30)$ ranges from $-59.056$ to 84.113, while $CAR(2,60)$ ranges from $-156.220$ to 89.728. These values indicate that market reactions vary considerably across observations, particularly over longer horizons.

\begin{table}[H]
\centering
\caption{Results of CAR$(a,b)$ regressions based on Equation \ref{CAR_reg}}
\begin{tabular}{lccc}
 & $CAR(-1,1)$ & $CAR(2,30)$ & $CAR(2,60)$ \\
 \\
$(Intercept)$ & -2.881 (2.210) & -2.914 (2.749) & -6.617 (4.047) \\
Dispersion & 1.140 (25.231) & -52.925 (22.352)** & -30.622 (42.373) \\
UE & 7.004 (5.165) & 1.853 (3.602) & 1.824 (3.175) \\
Volatility & 0.143 (0.145) & -0.095 (0.402) & -0.465 (0.481) \\
Volume & 0.233 (0.176) & 0.294 (0.207) & 0.472 (0.362) \\
Leverage & -0.005 (0.005) & 0.003 (0.007) & 0.001 (0.010) \\
ROA & -0.026 (0.015)* & 0.044 (0.022)** & 0.044 (0.037) \\
Mkt\_Cap & 0.056 (0.142) & -0.167 (0.213) & -0.011 (0.375) \\
Length & -0.910 (0.446)** & -0.140 (0.467) & -0.001 (0.873) \\
\\
$Observations$ & 3,053 & 3,053 & 3,053 \\
$R^2$ & 0.019 & 0.006 & 0.007 \\
\end{tabular}

\vspace{0.2cm}
\begin{flushleft}
\footnotesize
Day 0 is the earnings conference call date. Standard errors, reported in parentheses, are robust to heteroskedasticity following \citet{white1980heteroskedasticity} and two-way clustered at the firm and quarter level following \citet{petersen2008estimating}.
\\
*** p$<$0.01, ** p$<$0.05, * p$<$0.1.
\end{flushleft}
\label{tab:CAR}
\end{table}

Table \ref{tab:CAR} reports the results of the regression analysis of cumulative abnormal returns across the three event windows. The coefficient on Dispersion is not statistically significant in the short event window $CAR(-1,1)$, suggesting that semantic dispersion does not explain the immediate market reaction around the earnings call. However, focusing on $CAR(2,30)$, the coefficient on Dispersion is negative and statistically significant at the 5\% level, with an estimated coefficient of $-52.925$ and corresponding p-value of $1.795\%$. This result indicates that higher levels of semantic dispersion are associated with lower cumulative abnormal returns in the month following the event.
The effect does not persist over the longer $CAR(2,60)$ window, where the coefficient remains negative but is no longer statistically significant. Overall, this pattern suggests that the market does not immediately incorporate the information conveyed through higher semantic dispersion, as shown in the $CAR(-1,1)$ window. Instead, the negative implications associated with greater dispersion appear to become clearer in the days following the earnings call, leading to lower cumulative abnormal returns over the $CAR(2,30)$ window. This evidence is consistent with the interpretation that management may increase semantic dispersion when communicating unfavorable information, and that investors gradually recognize such negative signals over the medium term. Therefore, semantic dispersion does not appear to have a significant effect in the very short term or over the longer horizon, but it is relevant over the $CAR(2,30)$ window.
Among the control variables, unexpected earnings, volatility, trading volume, leverage, and market capitalization are generally not statistically significant across the three specifications. The only exceptions are $ROA$ and speech length in the $CAR(-1,1)$ specification, and $ROA$ in the $CAR(2,30)$ specification.

\begin{table}[H] 
\centering 
\caption{Results of CAV$(a,b)$ regressions based on Equation \ref{CAV_reg}} 
\begin{tabular}{lccc} 
& $CAV(-1,1)$ & $CAV(2,30)$ & $CAV(2,60)$ \\ 
\\ 
$(Intercept)$ & 9.623 (0.804)*** & 31.700 (1.909)*** & 62.774 (3.033)*** \\ 
Dispersion & -35.899 (30.884) & 79.924 (76.548) & 217.358 (112.444)* \\ 
Dispersion$^2$ & 987.443 (930.218) & -3395.813 (2580.589) & -7690.707 (3877.508)** \\ 
UE & 0.082 (0.361) & 1.209 (2.490) & 0.721 (5.349) \\ 
Volatility & -0.094 (0.092) & -0.356 (0.395) & -1.030 (0.712) \\ 
Leverage & -0.012 (0.003)*** & 0.009 (0.008) & 0.001 (0.014) \\ 
ROA & -0.001 (0.009) & -0.054 (0.022)** & -0.116 (0.037)*** \\ 
Mkt\_Cap & -0.319 (0.083)*** & -0.312 (0.136)** & -0.389 (0.272) \\ 
Length & 0.171 (0.176) & 0.817 (0.472)* & 1.111 (0.870) \\ 
\\ 
Observations & 3,053 & 3,053 & 3,053 \\ 
$R^2$ & 0.043 & 0.010 & 0.011 \\ 
\end{tabular} 

\vspace{0.2cm} 

\begin{flushleft} 
\footnotesize
Day 0 is the earnings conference call date. Standard errors, reported in parentheses, are robust to heteroskedasticity following \citet{white1980heteroskedasticity} and two-way clustered at the firm and quarter level following \citet{petersen2008estimating}.
\\
*** p$<$0.01, ** p$<$0.05, * p$<$0.1.
\end{flushleft}

\label{tab:CAV}
\end{table}

Table \ref{tab:CAV} reports the results of the regressions of $CAV(a, b)$ on Dispersion and firm-level control variables. The estimates show no statistically significant association between semantic dispersion and cumulative abnormal volume over the short- and medium-term event windows, as measured by $CAV(-1,1)$ and $CAV(2,30)$. In both specifications, the coefficients on Dispersion and Dispersion$^2$ are statistically insignificant. This suggests that semantic dispersion does not have an immediate or clearly distinguishable effect on abnormal trading volume around the event date or during the subsequent weeks. The results for the longer event window provide evidence of a nonlinear relationship between semantic dispersion and cumulative abnormal volume. In the $CAV(2,60)$ specification, the coefficient on Dispersion is positive and statistically significant at the 10\% level, whereas the coefficient on Dispersion$^2$ is negative and statistically significant at the 5\% level. The evidence therefore would point to a concave relationship, contrary to the theoretical expectation that trading volume would increase in response to both highly positive and highly negative information.
In the $CAV(2,60)$ specification, the estimated coefficients imply a turning point of approximately 0.014. This pattern is consistent with an inverted U-shaped relationship of the type discussed by \citep{lind2010or, haans2016thinking}. Nevertheless, the evidence should be interpreted cautiously, given the relatively weak statistical significance of the linear term. The results should not be interpreted as conclusive evidence of an inverted U-shaped effect. Rather, they provide suggestive evidence that the association between semantic dispersion and cumulative abnormal volume weakens, and may eventually become negative, at relatively high levels of dispersion.

Among the control variables, Leverage is negative and statistically significant only in the short-window specification. $ROA$ becomes negative and statistically significant over longer horizons, while Market Capitalization is negatively associated with $CAV$. Volatility and unexpected earnings are not statistically significant in any specification, whereas transcript length is positive and weakly significant only for $CAV(2,30)$.

\section{Conclusions}\label{Conclusion}

Investors increasingly rely on a broad and heterogeneous set of public information sources to form expectations about firms’ future stock returns. 

We examined whether high semantic dispersion in earnings conference calls is associated with lower future cumulative abnormal stock returns. Semantic dispersion is measured using cosine similarity across sentences within each earnings call. The underlying hypothesis is that, when managers communicate unfavorable information to the market, they may dilute the strength and clarity of their message by adding irrelevant details \citep{fanning2015unintended}, excessive information \citep{o1980individuals, eppler2004concept}, or making the overall communication more dispersed \citep{li2019topical} and difficult to process. As a result, investors may fail to fully incorporate the informational content of highly dispersed calls immediately.

Our findings would suggest that higher semantic dispersion is associated with negative cumulative abnormal returns over the 30-day period following the earnings conference call, with statistical significance at the 5\% level. However, this effect is not observed immediately around the event date, nor does it persist over a 60-day horizon. Although statistically significant, the estimated effect appears to be economically modest. However, this limited magnitude is consistent with the multifactorial nature of stock returns, which reflect the simultaneous influence of numerous firm-specific, market-wide, and macroeconomic determinants. Since semantic dispersion represents only one of the many signals incorporated into prices, even a relatively small incremental effect may still be economically informative. 

These results would indicate that semantic dispersion is not priced immediately after the conference call. Rather, the evidence is consistent with the view that more dispersed managerial communication reduces clarity, increases investors’ processing costs, or signals greater informational complexity, thereby generating a delayed negative market reaction.
This interpretation is also consistent with the idea that managers may increase semantic dispersion when disclosing unfavorable information. Investors may gradually recognize the negative signals embedded in the call, leading to a delayed adjustment in stock prices. In this sense, semantic dispersion may capture a dimension of managerial communication that is not immediately observable through traditional measures of tone or sentiment.
This pattern is consistent with the possibility that excessively dispersed communication becomes opaque and more difficult for investors to process, reducing their willingness or ability to trade on the information conveyed during the call.

This study is subject to some limitations. In particular, the empirical analysis is based on a relatively small sample of 100 firms observed over an 11-year period. Future research could extend the analysis by using a larger dataset, both in terms of the number of firms and the time horizon considered. It would also be valuable to examine whether the effect of semantic dispersion has changed over time, especially given the increasing availability of textual data, advances in natural language processing, and the growing sophistication of investors’ information-processing tools.

\bibliographystyle{plainnat} 
\bibliography{biblio_CB_speeches}

\end{document}